# FeRh films on Ni-nanowire-filled porous alumina: substrate strain, out-of-plane remanence and a memory of the magnetic preparation carried through the metamagnetic transition

Gerson de C. P. de A. Pessotto[1], Karel M. Rey[1], Daniel R. Cornejo[1]*

[1] Department of Materials Physics and Mechanics, Institute of Physics, University of São Paulo, São Paulo, Brazil

* Corresponding author: cornejo@usp.br

## Abstract

FeRh films were co-sputtered simultaneously onto porous anodic alumina (AAO) templates partially filled with Ni nanowires, onto AAO without Ni and onto Si, either at 525 °C (S500) or at 600 °C followed by a 1 h anneal (S600tt). The films are Rh-rich ($Fe_{41}Rh_{59}$ and $Fe_{43}Rh_{57}$) and B2-ordered. The porous template doubles the lattice distortion of the antiferromagnetic (AFM) phase with respect to the film on Si (−0.41% against −0.20% at 525 °C), and the higher-temperature protocol leaves AFM and ferromagnetic (FM) regions coexisting at room temperature. The nanowires fix the remanent state of the composite: after out-of-plane saturation its remanence stays out of plane within 4° at low temperature and at 448 K, whereas on Si it relaxes towards the film plane, so that the FeRh layer of the composite retains only a few percent of its in-plane remanence. The 525 °C composite also carries a memory of the out-of-plane preparation through the transition: the in-plane moments measured on warming after opposite remanent states differ by a remanent term equal to $(3.1 \pm 0.2)\%$ of the FM moment from 250 to 450 K, the same in zero field and at 25 Oe, which is carried by the residual FM regions and inherited by the FM phase as it forms. This term accounts for the apparent shift of the transition between remanent states and is absent ($\leq 0.3\%$) in the film grown on AAO without Ni in the same run and in the 600 °C composite. At 11 kOe the 600 °C film transforms over half the temperature range of the 525 °C film (38 against 78 K), with twice the transition entropy (4.8 against 2.4 $J\ kg^{-1}\ K^{-1}$).

**Keywords:** FeRh; metamagnetic transition; anodic aluminium oxide; Ni nanowires; strain; remanence; magnetic history

## 1. Introduction

Near-equiatomic B2-ordered FeRh undergoes a first-order transition from an antiferromagnetic (AFM) ground state to a ferromagnetic (FM) state slightly above room temperature [1,2]. The transition is accompanied by an isotropic volume expansion of about 1%, a large drop in resistivity and a large entropy change, which gives bulk alloys a giant inverse magnetocaloric effect [2,3]. This coupling between magnetic, structural and electronic degrees of freedom underlies proposals for heat-assisted magnetic recording [4], electric-field control of magnetic order [5], antiferromagnetic memory [6] and multicaloric cooling [7].

In films, the transition temperature, its width and its hysteresis depend strongly on composition, chemical order and strain [8,9]. Because the transformation involves a volume change, the elastic boundary conditions imposed by the substrate shift the balance between the phases, and local variations of strain and composition produce a distribution of local transition temperatures. Imaging shows that the transformation proceeds by heterogeneous nucleation of FM regions followed by growth and coalescence, with nucleation sites controlled by interfaces, defects and thickness variations [10–12]. FM regions can also persist far below the transition, stabilized by local strain or composition [13], and uncompensated moments survive in the AFM phase, where they couple by exchange to the FM regions that form on warming [14]. Such pinned moments and residual FM nuclei give FeRh a magnetic memory: the orientation imposed in one FM state can be recovered after passing through the AFM phase, as shown by transport in epitaxial films [15] and, recently, by stray-field imaging of patterned structures [16]. Nanostructuring preserves the metamagnetic transition while changing its temperature and kinetics [17,18], and the composition window of the single-phase B2 alloy is narrow: Rh-rich films tend to form the paramagnetic fcc $\gamma$ phase [19].

Porous anodic aluminium oxide (AAO) is an unusual substrate for FeRh. Its surface is laterally structured on the scale of tens of nanometres [20,21], it is mechanically compliant, and its pores can be filled with a second magnetic material [22]. A FeRh film grown on Ni-filled AAO forms a composite in which a layer whose in-plane moment switches on above room temperature sits above an array of nanowires with strong out-of-plane shape anisotropy and a temperature-dependent magnetoelastic anisotropy [23,24]. Such composites raise two questions: how the template changes the structure and transition of the film, and whether the magnetic state of the wires, which can be set independently with a field, influences the film.

Here we address both questions by comparing FeRh films grown on Ni-filled AAO with films grown simultaneously on Si and on AAO without Ni. To our knowledge, FeRh films on Ni-nanowire arrays have not been studied before, and same-run controls of this kind are rare for nanostructured substrates. We show that the template doubles the lattice distortion of the AFM phase, that the nanowires keep the remanence of the composite out of plane and suppress the in-plane remanence of the FeRh layer, and that the 525 °C composite carries a memory of the out-of-plane preparation through the transition, which is absent in the film grown on AAO without Ni in the same run. In contrast with the imaging and transport studies of FeRh memory [15,16], which follow the orientation of the FM state on a local scale or in single-crystal films, our magnetometry data measure the memory as a fraction of the whole FM moment, show that it does not depend on the measuring field and that it stays constant while the FM phase grows, and demonstrate that, at low field, it can mimic a shift of the transition. We also compare the two growth protocols through model-independent descriptors of the transition and the transition entropy.

## 2. Experimental methods

### 2.1. Templates and Ni nanowires

AAO templates were prepared from Al foils (99.997%, Alfa Aesar) by two-step anodization in 0.3 M oxalic acid at 5 °C and 40 V [20,21]. The first anodization (30 min) was followed by dissolution of the oxide in 0.3 M chromic acid and 0.2 M phosphoric acid at 60 °C, and the second anodization lasted 2 h. Atomic force microscopy showed a hexagonal pore arrangement with a mean pore diameter of 60 nm [25]. Ni was grown in the pores by AC electrodeposition at 20 $V_{rms}$ and 100 Hz for 120 s [22,25]. A reference template prepared under the same conditions and capped with Nb shows an alumina thickness of about 3.3 µm and nanowires up to about 1.4 µm long (Fig. 1e). Before film deposition, the templates were cleaned ultrasonically in isopropyl alcohol for 60 min at about 45 °C and dried for 60 min at about 70 °C.

### 2.2. FeRh deposition and sample set

FeRh was co-deposited by DC magnetron sputtering from Fe and Rh targets (99.99%) at 200 W and 110 W, respectively, for 45 min, with a base pressure of $5 \times 10^{-7}$ Torr, 5 mTorr of Ar (99.9999%, 20 sccm) and continuous rotation of the substrate holder. The substrates were mounted on a Cu holder and held at the deposition temperature for 1 h before deposition, and cooled naturally afterwards. Two protocols were used: a nominal substrate temperature of 525 °C (sample S500), and 600 °C followed by an in situ anneal of 1 h at 600 °C (sample S600tt). In each run, FeRh was deposited simultaneously on Ni-filled AAO and on Si (Si500, Si600tt); in the 525 °C run, a film was also grown on AAO without Ni. Table 1 summarizes the sample set.

***Table 1.*** *Samples. Thickness and composition were measured on the Si companion of each run.*

| Sample | Substrate | Protocol | FeRh thickness (nm) | Composition (RBS) |
| --- | --- | --- | --- | --- |
| S500 | AAO + Ni nanowires | 525 °C | 380 ± 10 | $Fe_{41(2)}Rh_{59(3)}$ |
| AAO500 | AAO, no Ni | 525 °C | 380 ± 10 | $Fe_{41(2)}Rh_{59(3)}$ |
| Si500 | Si | 525 °C | 380 ± 10 | $Fe_{41(2)}Rh_{59(3)}$ |
| S600tt | AAO + Ni nanowires | 600 °C + 1 h anneal | 230 ± 10 | $Fe_{43(2)}Rh_{57(3)}$ |
| Si600tt | Si | 600 °C + 1 h anneal | 230 ± 10 | $Fe_{43(2)}Rh_{57(3)}$ |

## 2.3. Structural characterization

Cross-sections were imaged by field-emission SEM. Attempts to prepare cross-sections of the composites (ion milling, cutting, diamond sawing of embedded samples and cryogenic fracture) failed because of the ductile Al base, so the film thicknesses were measured on the Si companions (Fig. 1d). The surface of the composites was imaged in plan view and at the edges of surface cracks, where the film and the top of the alumina are exposed (Fig. 1b,c). Composition was determined by Rutherford backscattering spectrometry (RBS), with detectors at 170° and 120° and simulations in SIMNRA [26]. Compositions were obtained on the Si companions; on the composites, a multilayer model gave a qualitative depth profile. X-ray diffraction (XRD) was measured in $\theta$–$2\theta$ geometry with Cu $K\alpha$ radiation between 25° and 105° in steps of 0.02° (1 s per step), with the sample spinning at 60 rpm, on virgin samples. Lattice distortions are given as $(a - a_0)/a_0$ with $a_0 = 2.983$ Å for bulk B2 FeRh [19].

## 2.4. Magnetic measurements

Magnetization was measured in a vibrating sample magnetometer with a liquid-nitrogen flow cryostat. Hysteresis loops were measured up to ±11 kOe at low temperature (120 K for S500, Si600tt and the bare template; 200 K for S600tt, Si500 and the film on AAO without Ni, which were not cooled further) and at 448 K, where FeRh is mostly AFM and FM, respectively, with the field in the film plane (in plane) and along the nanowires (out of plane). The remanence was measured as a function of the rotation angle $\theta$ of the sample at zero field after saturation in plane or out of plane, at the same temperatures, and fitted with $M_R(\theta)/M_{R,max} = \cos(\theta + \varphi)$, where $\varphi = 0°$ and $90°$ correspond to remanence in plane and out of plane, respectively.

The specific magnetization $\sigma$ of the films was obtained by dividing the FeRh moment, after subtraction of the template signal, by the film mass $m = \rho A t$, where $t$ is the thickness of the Si companion (Table 1), $\rho$ the density of B2 FeRh of the measured composition (10.4 and 10.3 $g\ cm^{-3}$ for S500 and S600tt) and $A$ the area of the sample (about 0.4 $cm^2$). This gives $m \approx 0.15$ mg for S500 and 0.10 mg for S600tt. The absolute values of $\sigma$ therefore carry an uncertainty of about 10% from the area and thickness, whereas ratios, percentages and characteristic temperatures do not depend on this normalization.

For the $M(T)$ measurements, the remanent state was prepared at 120 K by saturating the sample out of plane in 11 kOe and removing the field. The opposite states $M_R^+$ and $M_R^-$ were obtained by rotating the sample by 180° about the vertical axis before saturation, so that the electromagnet followed the same field history in both cases (every preparation cycle ended at +11 kOe) and only the orientation of the sample was reversed. The ac-demagnetized state was obtained with an alternating field decreasing from saturation in steps of 100 Oe. The sample was then rotated to bring the film plane parallel to the field, a field of 25 Oe (or zero) was applied, and the magnetization was recorded on warming at 1.2–1.8 K $min^{-1}$ up to 448 K (S600tt from 200 K). Ni-filled AAO without FeRh was measured with the same sequence: the half-difference between its $M_R^+$ and $M_R^-$ curves stays below 13 μemu over the whole range, and its signal was subtracted as a background. For S600tt the $M_R^+$ and $M_R^-$ runs at 25 Oe were repeated, which gives the run-to-run reproducibility: ±3 K in the fitted transition temperatures and ±2% in the moment at 448 K (one run, displaced by about 30 K, was discarded). M(T) was also measured on warming in an in-plane field of 11 kOe, where all components are saturated. The FeRh contribution to the loops was obtained by subtracting the signal of Ni-filled AAO measured under the same conditions, and magnetizations are normalized by the FeRh mass. Because this mass includes the γ phase, specific magnetizations are lower bounds for the B2 phase.

# 3. Results

## 3.1. Structure, composition and strain

The RBS depth profile of the composites shows, from the top, the FeRh film, a layer containing Fe and Rh within the alumina, an alumina layer without Ni, Fe or Rh, and a Ni-containing layer corresponding to nanowires about 2 μm long. FeRh thus partially fills the pore openings, and a section of empty pores separates the film from the nanowire tips, so that there is no direct contact between FeRh and Ni (Fig. 1a).

The SEM images of S500 agree with this picture (Fig. 1b). At the edge of a surface crack, the top of the alumina shows the columnar pore structure, and the FeRh surface above it is granular, with a lateral period close to the pore spacing of about 100 nm: the film covers the template continuously but replicates its pore pattern, so the interface and the free surface are both laterally modulated on the scale of the pores. At low magnification (Fig. 1c), the surface of the composite is divided by a network of cracks into plates about 100–300 μm across. The cracks most likely formed on cooling after deposition, through the thermal-expansion mismatch between the film, the alumina and the Al base. They can relax the stress over long distances, but the plates are thousands of times larger than the pore spacing, so the lattice distortions measured by XRD (Table 2) describe the strain within each plate. The plates are also much larger than the FM regions involved in the transition, and they are not expected to affect the magnetometry.

Both compositions lie on the Rh-rich side of the single-phase B2 region [19], where coexistence with γ-FeRh is expected. The XRD patterns (Fig. 1f) show the fundamental and superlattice reflections of B2 FeRh, which confirm chemical order, together with γ-FeRh (200) and (311), the Al substrate, alumina, and a weak reflection assigned to hcp Ni, which is known to be stabilized in template-grown nanowires [27]. The B2 reflections of S500 are single, whereas those of S600tt are split (inset of Fig. 1f) and are described by two B2 phases. As in earlier work on FeRh films on Si [28], we assign the larger lattice parameter ($\alpha'$) to FM and the smaller ($\alpha''$) to AFM regions that coexist at room temperature; their difference, 0.33%, matches the linear expansion across the transition [2,8].

Table 2 compares the lattice parameters with those of the Si companions. The protocol sets the sign of the distortion on both substrates: the AFM phase is compressed after growth at 525 °C and expanded after growth at 600 °C and annealing. The template amplifies the distortion. At 525 °C the compression is twice as large on AAO as on Si (−0.41% against −0.20%), and at 600 °C both B2 phases are expanded by a further 0.17–0.20% on AAO. Since the films of each pair were grown in the same run, the difference is due to the substrate. Lower-temperature growth on a compliant, laterally structured template limits the relaxation of growth stress, and the thermal-expansion mismatch between FeRh, alumina and Al during cooling may add to it [29].

***Table 2.*** *Lattice parameters of the B2 phases and distortion relative to $a_0$ = 2.983 Å [30].*

| Sample | $\alpha''$ (AFM), a (Å) | $\Delta a/a_0$ (%) | $\alpha'$ (FM), a (Å) | $\Delta a/a_0$ (%) |
| --- | --- | --- | --- | --- |
| S500 (AAO + Ni) | 2.971(4) | −0.41 | — | — |
| Si500 | 2.977(4) | −0.20 | — | — |
| S600tt (AAO + Ni) | 2.988(4) | +0.17 | 2.998(8) | +0.50 |
| Si600tt | 2.983(4) | 0.00 | 2.992(4) | +0.30 |

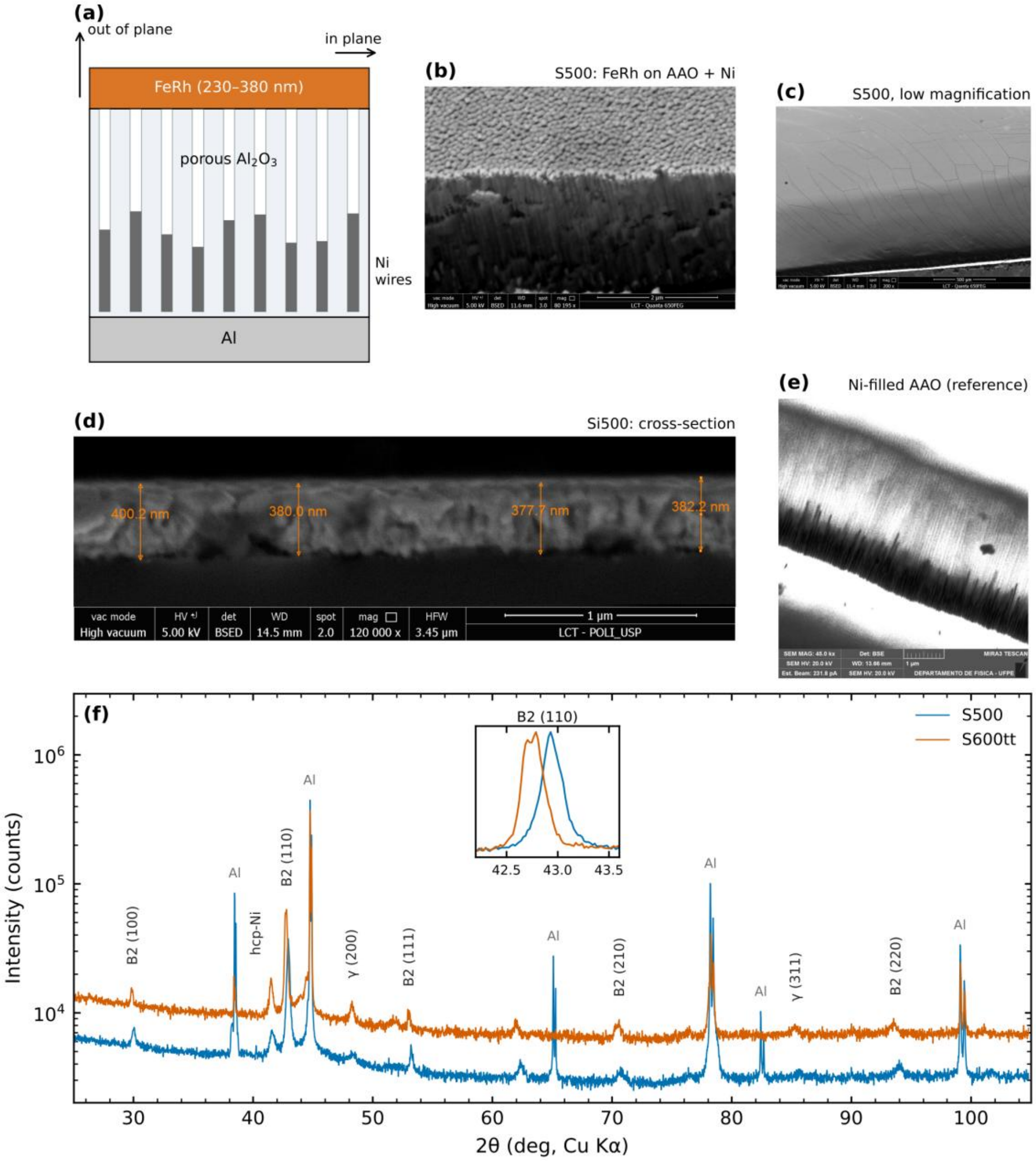

**Figure 1.** (a) Schematic cross-section of the composite (not to scale), with the field directions used throughout. (b) SEM of S500 at the edge of a surface crack: granular FeRh surface replicating the pore pattern (top) above the columnar alumina (bottom). (c) S500 at low magnification, showing the crack network of the film. (d) Cross-sectional SEM of the FeRh film grown on Si at 525 °C (Si500), from which the thickness was obtained. (e) SEM of a reference Ni-filled AAO template prepared under the same

conditions (Nb-capped), showing the alumina layer and the partially filled pores (nanowires dark). (f) XRD patterns of S500 and S600tt; inset: B2 (110) reflection, single for S500 and split for S600tt. Unlabelled weak peaks near 62° belong to the alumina template. SEM images from [30].

### 3.2. Hysteresis of the composite

Figure 2 shows the loops of S500 and S600tt. At low temperature (120 K for S500, 200 K for S600tt) both samples retain an FeRh moment: after subtraction of the template, the in-plane specific magnetization at 10 kOe is $15.8 \pm 0.8$ emu $g^{-1}$ for S500 and $3.6 \pm 0.2$ emu $g^{-1}$ for S600tt, against $59 \pm 3$ and $82 \pm 4$ emu $g^{-1}$ at 448 K. S500 thus keeps 27% of its high-temperature moment in a residual FM fraction, and S600tt only 4%. Such residual FM regions are typical of strained or nanostructured FeRh [13]. At 448 K the in-plane response is dominated by the FeRh film, while the out-of-plane loops are not saturated at 11 kOe because of the demagnetizing field of the film.

The coercive fields (Table 3) show how the components combine. In plane, all films become softer when FeRh becomes FM, with or without nanowires. Out of plane, the coercivity of the films without Ni also decreases on warming (428 → 212 Oe on AAO and 381 → 138 Oe on Si at 525 °C), whereas that of S500 increases (409 → 603 Oe), as does that of the bare Ni template (721 → 944 Oe), and that of S600tt stays close to the template values (800 Oe at 200 K, 706 Oe at 448 K). The increase of the out-of-plane coercivity of Ni nanowires in alumina on warming is attributed to the magnetoelastic anisotropy produced by the thermal-expansion mismatch with the template [23,24]. The out-of-plane coercivity of the composite therefore follows the nanowires, and the composite coercivities should be read as switching fields of two superposed components; at 448 K the zero crossing of the out-of-plane loop is lowered by the unsaturated, nearly linear response of the FM film.

***Table 3.*** *Coercive fields (Oe) from the raw loops, mean of the two branches (branch asymmetry ≤ 25 Oe). Low temperature is 120 K for S500, Si600tt and the bare template and 200 K for the other films. Values with ± are mean and standard deviation of repeated loops (11 for S500, 25 for S600tt).*

| Sample | In plane, low T | In plane, 448 K | Out of plane, low T | Out of plane, 448 K |
| --- | --- | --- | --- | --- |
| Ni-filled AAO (120 K) | 309 | 234 | 721 | 944 |
| S500, AAO + Ni (120 K) | 303 | 112 | 409 ± 9 | 603 |
| AAO500, no Ni (200 K) | 386 | 171 | 428 | 212 |
| Si500 (200 K) | 497 | 93 | 367 ± 15 | 138 |
| S600tt, AAO + Ni (200 K) | 340 | 133 | 800 ± 30 | 706 |
| Si600tt (120 K) | 298 | 53 | 353 | 266 |

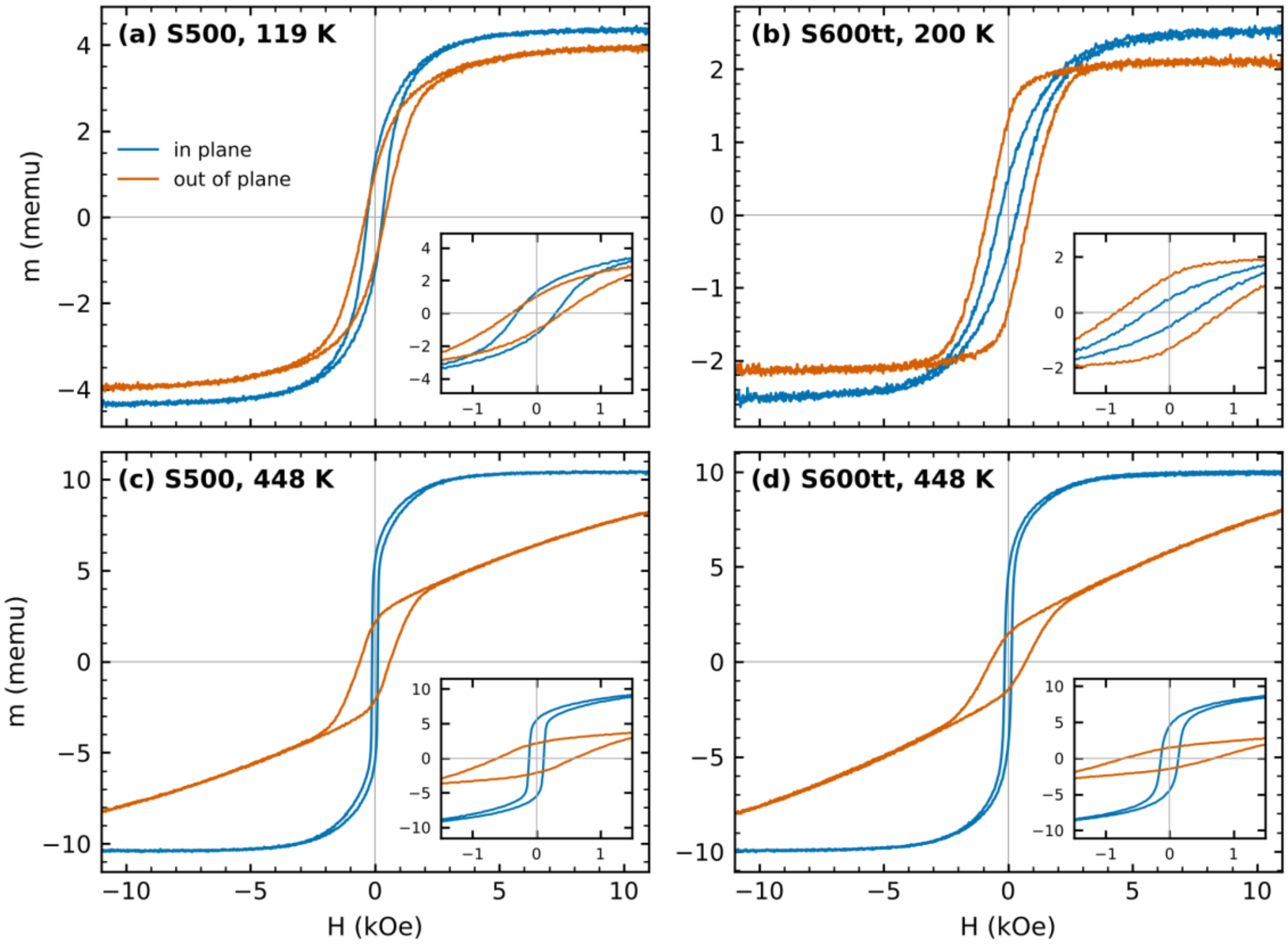

**Figure 2.** Hysteresis loops of the composites (total moment, without background subtraction) measured in plane and out of plane, from the raw VSM files: (a) S500 at 119 K, (b) S600tt at 200 K, (c) S500 at 448 K, (d) S600tt at 448 K. Insets: low-field region.

### 3.3. The nanowires keep the remanence out of plane

The angular dependence of the remanence (Fig. 3, Table 4) shows the clearest effect of the nanowires. After in-plane saturation, the remanence of all samples stays in plane ($|\varphi| \leq 5.4°$). After out-of-plane saturation, the films on Si do not keep an out-of-plane remanence. At low temperature, when FeRh is mostly AFM, the remanence of Si500 (200 K) and Si600tt (120 K) is tilted towards the plane by 41° and 23°; at 448 K, when FeRh is FM, it lies in the plane ($|\varphi| \leq 3.4°$), as expected for a film whose shape anisotropy dominates. In the composites, in contrast, the remanence after out-of-plane saturation stays out of plane within 4° at both temperatures (86.2–86.5° for S500, 87.9–89.7° for S600tt).

This is not just the moment of the wires outweighing that of the film. At 450 K the in-plane remanence of S500 after in-plane saturation (5.3 memu in the raw rotation data) is about 2.5 times larger than the out-of-plane remanence after out-of-plane saturation (2.1 memu). If the FeRh layer relaxed into the plane coherently after out-of-plane saturation, as it does on Si, the total remanence would lie only about 20° from the plane, instead of the observed 86°. The FeRh layer of the composite therefore retains only a small net in-plane remanence after out-of-plane saturation, 3–6% of the value after in-plane saturation (an in-plane projection of 0.16 memu at 448 K): its in-plane magnetization breaks up into regions with no common direction, or stays partly out of plane. The second option is supported by the out-of-plane remanence, which doubles from 1.0 memu at 120 K, where it is dominated by the wires, to 2.1 memu at 448 K. A likely origin is the combination of the rough, porous interface, which removes the in-plane direction selected on Si by the small misalignment of the field, and the stray fields at the top of the nanowire array. A control on AAO without Ni was not measured in this geometry, so the present data do not separate the two contributions.

***Table 4.*** *Phase φ of the remanence (deg) from fits of the raw rotation data (Fig. 3). Low temperature: 120 K for S500 and Si600tt, 200 K for S600tt and Si500. Uncertainties from the fit residuals.*

| Sample | In-plane saturation, low T | In-plane saturation, 448 K | Out-of-plane saturation, low T | Out-of-plane saturation, 448 K |
| --- | --- | --- | --- | --- |
| S500 (AAO + Ni) | −1.1(2) | 0.6(2) | 86.5(3) | 86.2(5) |
| S600tt (AAO + Ni) | −5.4(3) | −0.9(2) | 89.7(3) | 87.9(3) |
| Si500 | −2.3(3) | −3.7(3) | −40.6(3) | −3.4(3) |
| Si600tt | −1.1(3) | −1.0(4) | −23.4(4) | −0.4(4) |

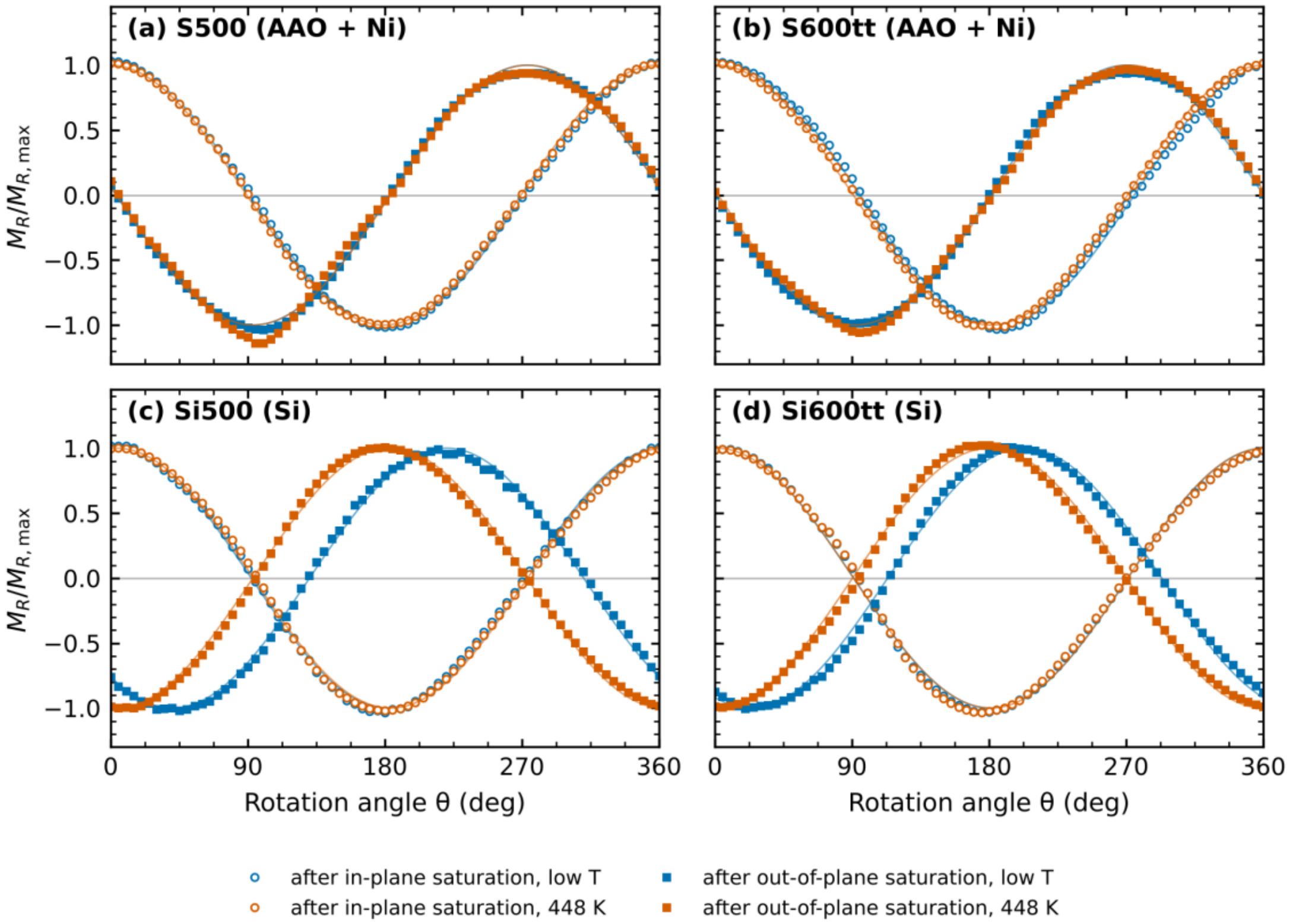

**Figure 3.** Remanent magnetization from the raw VSM files, normalized to the amplitude of the fit, as a function of the rotation angle θ after saturation in plane (open symbols) and out of plane (filled symbols), at low temperature (blue: 120 K for S500 and Si600tt, 200 K for S600tt and Si500) and at 448 K (orange), for (a) S500, (b) S600tt, (c) Si500 and (d) Si600tt. Lines: fits to $\cos(\theta + \varphi)$. $\theta = 0$ corresponds to the film plane.

### 3.4. Transition at high field and the effect of the growth protocol

At 11 kOe the FeRh layer and the wires are saturated, and $M(T)$ measures the transformed FM fraction (Fig. 5). To compare the transitions, $d\sigma/dT$ was described by the sum of two Gaussian components,

$$\frac{d\sigma}{dT} = A_1 \exp\left[-\frac{(T - T_1)^2}{\Delta T_1^2}\right] + A_2 \exp\left[-\frac{(T - T_2)^2}{\Delta T_2^2}\right] \quad (1)$$

and, to avoid relying on the decomposition, the temperatures $T_{10}$, $T_{50}$ and $T_{90}$ at which 10%, 50% and 90% of the transformation is completed were computed from the integrated fit (Table 5). In line with the picture of heterogeneous nucleation followed by growth [10,12], the broad low-temperature component is associated with the distribution of local nucleation events and the narrow component with the interval in which growth of the transformed regions dominates. The decomposition is phenomenological, and we do not assume that the components are distinct microscopic populations.

The transition of S600tt is centred at $T_{50} \approx 357$ K and is 38 K wide (10–90%), with the two components contributing almost equally. The transition of S500 is centred 43 K lower and is twice as broad (78 K), and 73% of it lies in the broad component. The integrated change, 41 emu $g^{-1}$ for S500 and 79 emu $g^{-1}$ for S600tt, agrees within 5% with the difference between the in-plane magnetizations at low temperature and 448 K from the loops (43 and 78 emu $g^{-1}$), which supports the subtraction of the template signal.

The field shift of the transition between 25 Oe and 11 kOe (Table 5) is $-1.8$ K $kOe^{-1}$ for S500 and $-1.6$ K $kOe^{-1}$ for S600tt, about twice the values for bulk and epitaxial FeRh ($-0.8$ to $-1.0$ K $kOe^{-1}$) [3,8,31]. With the Clausius–Clapeyron relation, $\Delta S = -\Delta\sigma\,(dT_t/dH)^{-1}$, these shifts and the magnetization changes give transition entropies of 2.4 J $kg^{-1}$ $K^{-1}$ for S500 and 4.8 J $kg^{-1}$ $K^{-1}$ for S600tt, compared with 12–14 J $kg^{-1}$ $K^{-1}$ for bulk alloys [3,31]. The sharper and more complete transition of S600tt thus doubles the entropy change. The reduction with respect to bulk reflects the $\gamma$-FeRh fraction, the incomplete transformation and, in S500, the residual FM fraction.

***Table 5.*** *Transition descriptors from fits of Eq. (1) to $d\sigma/dT$ at 11 kOe, and transition temperature $T_t$ (maximum of $d\sigma/dT$) at 25 Oe (mean of the remanent states) and 11 kOe, from the raw M(T) data.*

| Sample | $T_{10}$ (K) | $T_{50}$ (K) | $T_{90}$ (K) | Width 10–90% (K) | Broad component (%) | $\Delta\sigma$ fit / loops (emu $g^{-1}$) | $T_t$ 25 Oe / 11 kOe (K) | $dT_t/dH$ (K $kOe^{-1}$) | $\Delta S$ (J $kg^{-1}$ $K^{-1}$) |
| --- | --- | --- | --- | --- | --- | --- | --- | --- | --- |
| S500 | 268 | 314 | 347 | 78 | 73 | 41 / 43 | 358 / 338 | −1.8 | 2.4 |
| S600tt | 333 | 357 | 371 | 38 | 53 | 79 / 78 | 380 / 362 | −1.6 | 4.8 |

### 3.5. Memory of the out-of-plane preparation

Figure 4a shows the in-plane moment of S500 on warming at 25 Oe and in zero field after preparing the composite in the states $M_R^+$, ac-demagnetized and $M_R^-$. At 25 Oe the three curves differ: the moment at 448 K is 2.82, 2.66 and 2.28 memu ($\sigma$ = 18.8, 17.7 and 15.2 emu $g^{-1}$, a change of 24%), and the low-temperature tail of the transition is largest after $M_R^+$. In zero field the ac-demagnetized state has almost no in-plane moment at any temperature ($\leq 0.07$ memu), whereas $M_R^+$ and $M_R^-$ develop moments of opposite sign that grow through the transition and reach +0.33 and −0.25 memu at 448 K.

Both sets of curves are described by one decomposition. The half-difference $\Delta m = (m^+ - m^-)/2$ is the same in zero field and at 25 Oe within 0.03 memu over the whole temperature range (Fig. 4b). It is therefore not a response to the measuring field but a remanent moment whose sign follows the preparation. $\Delta m$ is already 0.05–0.06 memu at 200 K, where only the residual FM regions are present, and grows through the transition in proportion to the FM moment: from 250 to 448 K, $\Delta m = (3.1 \pm 0.2)\%$ of $m_{FM}(T)$, the moment measured at 11 kOe after subtraction of the wires. The FM regions formed on warming thus inherit, on average, the same small net in-plane orientation as the residual FM regions present before the transition. The symmetric part $(m^+ + m^-)/2$ coincides with the ac-demagnetized curve within 0.03 memu in zero field and within 0.12 memu (4%) at 25 Oe.

This has a direct consequence for the decomposition of Eq. (1) at 25 Oe (Table 6). Fitted separately, the $M_R^+$ and $M_R^-$ curves give broad components centred at $T_1$ = 326 and 339 K, while the narrow component stays at $T_2$ = 356–358 K and $T_{10}$ moves from 321 to 299 K. Adding and subtracting 0.031 $m_{FM}(T)$ to the symmetric part gives $T_1$ = 328 and 337 K and $T_{10}$ = 303 and 318 K. Because $m_{FM}$ grows over a wider temperature range than the field-aligned moment at 25 Oe, the remanent term mainly changes the low-temperature tail. The apparent shift of the broad component is therefore accounted for, within about 2 K, by the superposition of the preparation memory, and the data do not require the transformation temperatures to depend on the remanent state.

Three trivial origins can be excluded. The Ni-filled template measured with the same sequence gives $|\Delta m| \leq 0.013$ memu, less than 5% of the effect, and its signal does not follow the FM fraction (Fig. 4b). A residual field of the electromagnet would be the same for $M_R^+$ and $M_R^-$, because both states were prepared under an identical field history, so it cannot produce a term that is odd in the preparation. Run-to-run scatter, ±2% of the moment at 448 K from the repeated S600tt runs, is an order of magnitude smaller than the difference between $M_R^+$ and $M_R^-$ in S500.

The films grown in the same runs behave differently (Fig. 4c). $\Delta m/m_{FM}$ is $(0.0 \pm 0.2)\%$ for S600tt and $(-0.3 \pm 0.2)\%$ for the 525 °C film on AAO without Ni, although the latter keeps about 20% of its high-temperature moment at 200 K (from its loops), about half the fraction of S500 at the same temperature. Si500 shows an in-plane remanence after out-of-plane saturation, of opposite sign to that of S500 in our geometry ($\Delta m = -0.11 \pm 0.06$ memu at 200 K), consistent with the in-plane relaxation of its remanence (Section 3.3). Its moment at 448 K and 25 Oe, however, varies by a factor of six between nominally identical runs, so its $\Delta m/m_{FM} = (-3 \pm 5)\%$ is not determined. A reproducible, field-independent memory is therefore found only in the 525 °C composite.

***Table 6.*** *Parameters of Eq. (1) fitted to dm/dT of S500 at 25 Oe (raw VSM data), and for curves built as the symmetric part ± 0.031 $m_{FM}(T)$. Uncertainties ±2 K.*

| Curve (measured or model) | $T_1$ (K) | $\Delta T_1$ (K) | $T_2$ (K) | $\Delta T_2$ (K) | $T_{10}$ (K) | $T_{90}$ (K) |
| --- | --- | --- | --- | --- | --- | --- |
| $M_R^-$ | 339 | 37 | 358 | 11 | 321 | 369 |
| ac-demag. | 332 | 44 | 357 | 12 | 308 | 368 |
| $M_R^+$ | 326 | 49 | 356 | 12 | 299 | 368 |
| sym. − 0.031 $m_{FM}$ | 337 | – | 358 | – | 318 | 369 |
| sym. + 0.031 $m_{FM}$ | 328 | – | 357 | – | 303 | 368 |

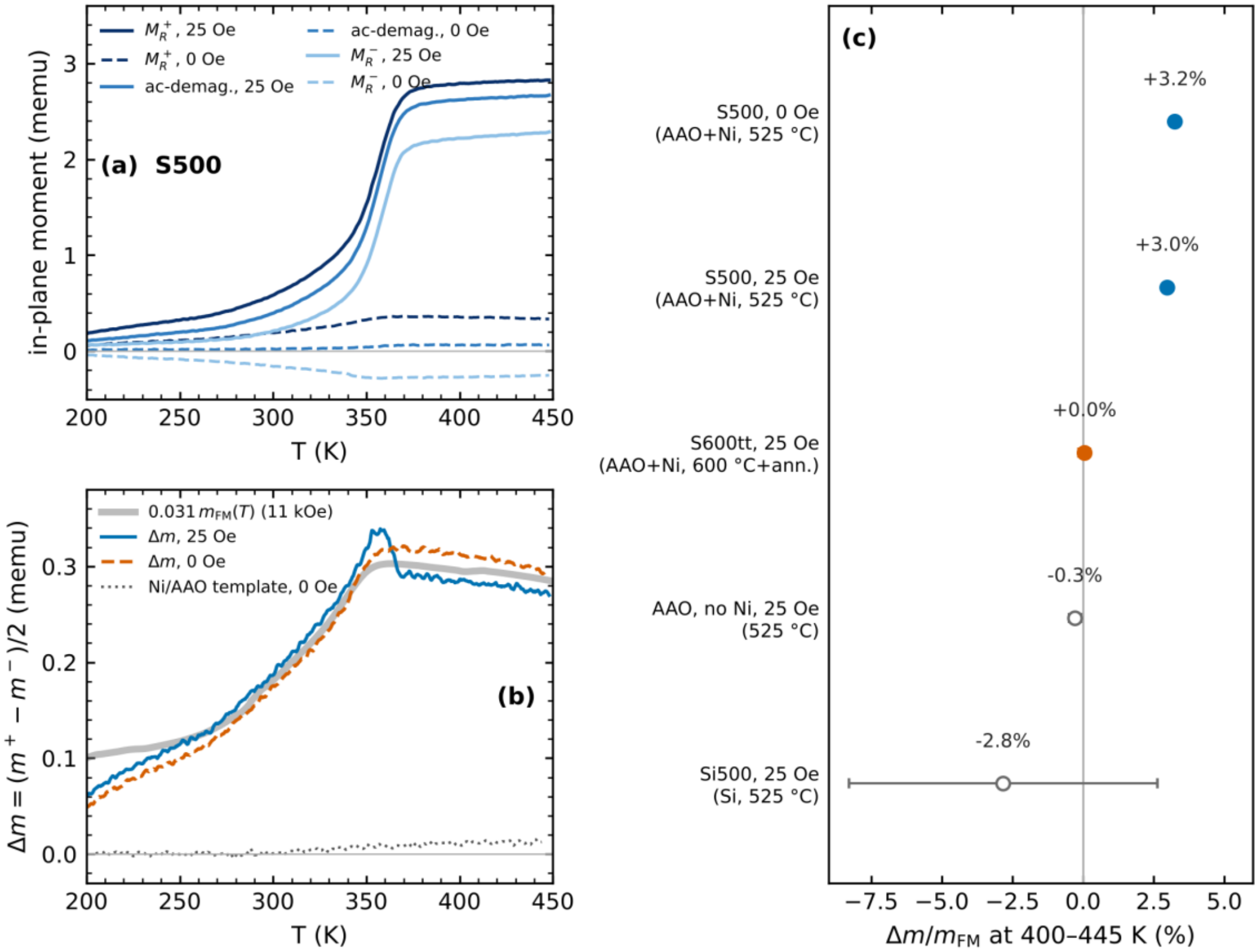

**Figure 4.** (a) In-plane moment of S500 on warming at 25 Oe (solid) and in zero field (dashed) after preparing the composite at 120 K in the states $M_R^+$, ac-demagnetized and $M_R^-$. (b) Half-difference $\Delta m = (m^+ - m^-)/2$ at 25 Oe and in zero field, compared with 3.1% of the FM moment $m_{FM}(T)$ from the 11 kOe curve after subtraction of the wires, and with the same half-difference for Ni-filled AAO without FeRh. (c) $\Delta m/m_{FM}$ averaged over 400–445 K for S500 and for the films grown in the same runs. Error bars: ±0.02 memu per run (run-to-run scatter of S600tt), or the standard error of repeated runs where available.

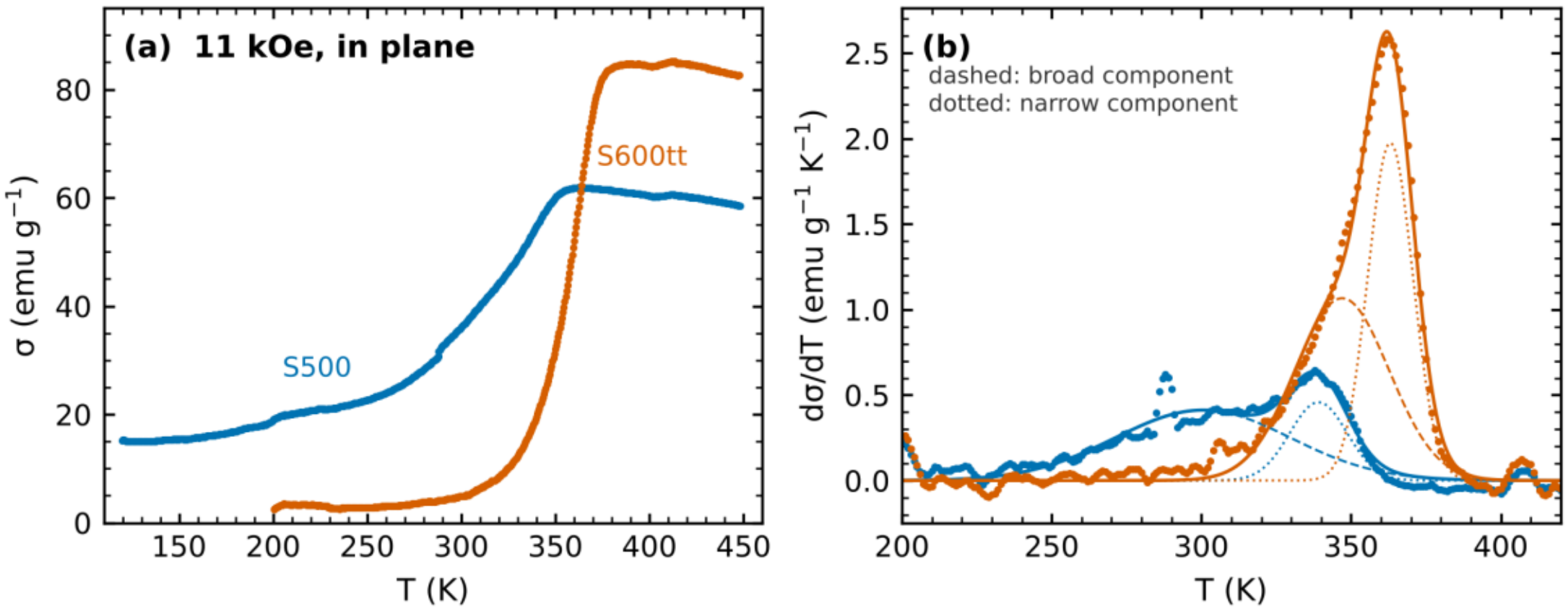

**Figure 5.** (a) In-plane M(T) at 11 kOe of S500 and S600tt from the raw VSM files, after subtraction of the Ni template signal. (b) $d\sigma/dT$ with fits of Eq. (1): sum (solid), broad (dashed) and narrow (dotted) components. The steps near 205 and 290 K in the S500 curve are measurement artefacts; the spike near 290 K was excluded from the fit.

# 4. Discussion

## 4.1. The template sets the strain, the protocol sets its sign

Growing the same film on Si and on AAO in the same run separates the role of the substrate from that of the protocol. The protocol determines whether the AFM phase is compressed or expanded and whether FM regions coexist at room temperature, on both substrates. The porous template amplifies the distortion in either direction. The transition follows the structure: the compressed, heterogeneous S500 film has a broad transition, a lower $T_{50}$, a residual FM fraction of 27% and a small entropy change, whereas the relaxed and annealed S600tt film transforms sharply and almost completely. Compression of the AFM lattice opposes the volume expansion needed to enter the FM state; its non-uniformity on a laterally structured substrate broadens the distribution of local transition temperatures and pins some regions in the FM state.

## 4.2. What the nanowires change

Two observations are specific to the composites. The first is the remanent state. On Si the film’s shape anisotropy rotates an out-of-plane remanence into the plane, while in the composites the remanence stays out of plane and the FeRh layer keeps only a few percent of its in-plane remanence (Section 3.3). The out-of-plane coercivity of the composites also follows the wires, which become harder on warming through their magnetoelastic anisotropy [23,24].

The second is the memory of the out-of-plane preparation (Section 3.5). It is odd in the preparation and independent of the measuring field. This excludes magnetostriction of the wires and magnetoelastic coupling through the template, which are even in the wire magnetization, an offset of the electromagnet, which is the same for both states, and a direct contribution of the template. Exchange coupling requires contact, which the RBS profile rules out. The mean dipolar field of a laterally extended array of uniformly magnetized wires vanishes above the array, and its periodic part decays as $\exp(-2\pi z/a)$, where $a \approx 100$ nm is the pore spacing, over the distance of about 1 μm between the wire tips and the film. In any case, a field acting on the phase boundary would shift the transition by only $-1.8$ K $kOe^{-1}$, and no shift beyond the superposition is observed.

The data establish where the memory is stored and how it propagates. $\Delta m$ is present before the transition, scales with $m_{FM}$ through it, and is absent in S600tt, whose residual FM fraction is only 4%. A constant fraction of 3% means that the regions transforming on warming adopt the in-plane orientation of the pre-existing FM regions with the same small net bias, as expected if they nucleate at, or are coupled across, the boundaries of the residual FM regions [10,12]. What sets the sign and size of the bias is less clear. The remanence of the composite is not exactly perpendicular to the film; it lies 2–4° from the normal (Section 3.3), and the in-plane projection of the remanence at 448 K, 0.16 memu, is of the same order as $\Delta m$. Such a tilt can originate in the wires, through the stray field at the irregular ends of the array, or in a small misalignment between the field and the film normal during preparation, whose in-plane component is also reversed by the 180° rotation. The present data cannot separate the two, and this is the main limitation of the study. The absence of memory in the film on AAO without Ni, grown in the same run, prepared with the same sequence and with a sizeable residual FM fraction, favours a role of the wires, but each piece was mounted separately, so a different tilt cannot be ruled out. We therefore do not assign the memory to the nanowires; we establish that it is stored in the FM regions of FeRh and carried through the transition, and that it is reproducible only in the 525 °C composite.

This picture connects our results with earlier observations of magnetic memory in FeRh. Uncompensated moments pinned in the AFM phase couple by exchange to the FM regions that form on warming [14], and a pinned population of this kind stores the direction of a previous FM state through the AFM phase, which is then recovered on reheating [16]; a related memory has been attributed to the anisotropy and site disorder of FM nuclei [15]. Our data add three quantitative elements, obtained on the whole sample rather than on a local scale: the memory is a fixed fraction of the FM moment throughout the transition, it is independent of the measuring field between 0 and 25 Oe, and it can be written by an out-of-plane preparation into a film whose easy plane is the film plane. They also show that, in low-field magnetometry, such a memory produces an apparent shift of the low-temperature part of the transition, which should be separated from genuine changes of the transformation before drawing conclusions on nucleation.

### 4.3. Outlook

These results identify the growth protocol and the template as the levers that control the strain and the sharpness of the transition, and the nanowire array as a means to fix the remanent state of the composite and, in films with a sizeable residual FM fraction, to write a magnetic memory that the FM phase carries through the transition. Exploiting this will require films whose residual FM fraction is controlled on purpose, preparation protocols that control the in-plane component of the remanence independently of the wires, field- and temperature-resolved imaging of the nucleation sites relative to the nanowire array, and controls grown on templates with and without Ni in the same run for every measurement geometry.

## 5. Conclusions

FeRh films grown simultaneously on Ni-filled porous alumina, on alumina without Ni and on Si separate the effects of the template, the nanowires and the growth protocol. The template doubles the lattice distortion of the AFM phase, whose sign is set by the protocol: compressive after growth at 525 °C (−0.41% on AAO against −0.20% on Si) and tensile, with FM/AFM coexistence at room temperature, after growth at 600 °C and annealing. The 525 °C composite retains 27% of its moment at 120 K and transforms over 77 K, with a transition entropy of $2.4\ \mathrm{J\ kg^{-1}\ K^{-1}}$; the 600 °C composite retains 4%, transforms over 38 K, and reaches $4.8\ \mathrm{J\ kg^{-1}\ K^{-1}}$. The nanowires keep the remanence of the composite out of plane within 4°, whereas on Si it relaxes into the plane, and the FeRh layer of the composite retains only a few percent of its in-plane remanence after out-of-plane saturation. In the 525 °C composite, the FM phase carries a memory of the out-of-plane preparation through the transition: a field-independent in-plane moment equal to 3.1% of the FM moment, odd in the preparation and absent ($\leq 0.3\%$) in the film grown on AAO without Ni and in the 600 °C composite. This memory accounts for the apparent dependence of the low-field transition on the remanent state, rules out an instrumental origin and identifies the residual FM regions as its carrier; the respective roles of the wires and of the preparation geometry remain to be separated. Beyond this system, the results show that a memory carried by residual FM regions can mimic a shift of the transition in low-field magnetometry, and that it should be checked for, for example with zero-field runs after opposite preparations, before field-dependent changes of the transition are attributed to nucleation.

## Acknowledgments

We thank the Laboratório de Análise de Materiais por Feixes Iônicos (LAMFI-USP) for the RBS measurements, the Laboratório de Cristalografia of the Instituto de Física (IFUSP) for the XRD measurements, and the Laboratório de Caracterização Tecnológica (LCT) and LabMicro of the Escola Politécnica (USP) for the SEM images. G. de C. P. de A. Pessotto, K. M. Rey and D. R. Cornejo acknowledge financial support from the Brazilian agencies CAPES, CNPq and FAPESP.

# Data availability

Data will be made available on request.